# Tunable single-photon scattering and reflection nonreciprocity in topological giant atom-waveguide coupled systems[*]

ZHU Yanfeng[1, 2], ZHANG Yuqing[1, 2], PENG Zhaohui[1, 2], QUAN Haiyan[1, 2], JI Beibei[1, 2], FU Xiangyun[1, 2], ZHU Zhonghua[1, 2,†], TAN Lei[3]

1. School of Physics and Electronic Science, Hunan University of Science and Technology, Xiangtan 411201, China
2. Hunan Provincial Key Laboratory of Intelligent Sensors and Advanced Sensor Materials, Xiangtan 411201, China
3. School of Physics Science and Technology, Lanzhou University, Lanzhou 730000, China

**Abstract** This paper investigates single-photon scattering and reflection nonreciprocity in a waveguide-QED system composed of a topological giant atom coupled to a one-dimensional infinite waveguide. The giant atom is formed by a finite Su-Schrieffer-Heeger (SSH) atomic chain, with only its first and last atoms coupled to the waveguide at two spatially separated points. In this configuration, the topological eigenmodes of the SSH chain and the accumulated propagation phase between the two coupling points jointly provide tunable degrees of freedom for manipulating single-photon transport. Using a real-space approach, we derive analytical expressions for the scattering amplitudes of a single photon incident from either the left or the right side of the waveguide. Based on these results, we systematically analyze the influence of the SSH topological phase, the accumulated phase, the number of atoms, atomic dissipation, and disorder on the scattering spectra.

The results reveal that the reflection of resonant photons can be continuously tuned by changing the ratio of the intracell to intercell coupling strengths in the SSH chain. In the topologically nontrivial phase, the broad reflection structure around resonance is predominantly associated with an edge-state-related scattering channel, whereas the sharp reflection peaks in the non-resonant region originate from bulk-state modes. Increasing the number of atoms in the SSH chain leads to more bulk-state-related reflection peaks, providing a direct means to engineer the spectral structure. The accumulated phase between the two coupling points not only shifts the frequencies of completely reflected photons but also periodically modulates the entire reflection spectrum. Furthermore, we examine the influence of three typical types of disorder: hopping-strength disorder, atomic-frequency disorder, and accumulated-phase disorder. The broad reflection structure near resonance is found to be relatively robust against these disorders, while the narrow bulk-state-related reflection peaks are more sensitive to parameter fluctuations.

When atomic dissipation and asymmetric waveguide couplings are included, the system exhibits pronounced reflection nonreciprocity, even though the transmission remains reciprocal. At specific accumulated phases, perfect nonreciprocal reflection for resonant photons can be achieved by jointly tuning the SSH topological parameter and the atomic dissipation rate. This nonreciprocal response is also periodically controlled by the accumulated phase. These findings reveal the cooperative role of topological edge modes and giant-atom interference in single-photon transport, offering a theoretical route toward designing tunable nonreciprocal quantum devices and enabling directional photon manipulation in quantum networks.

**Keywords** waveguide quantum electrodynamics; topological giant atom; single-photon scattering; nonreciprocity

doi: 10.7498/aps.75.20260530
cstr: 32037.14.aps.75.20260530

Funds: Project supported by the Scientific Research Fund of Hunan Provincial Education Department, China (Grant No. 19B206) and the National Natural Science Foundation of China (Grant Nos. 12375045, 11704115, 11405052).

† **Corresponding author:** E-mail: zhzhh@hnust.edu.cn

# 1 Introduction

Waveguide quantum electrodynamics (QED) systems serve as important platforms for investigating light-matter interactions and have attracted extensive attention in recent years[1-3]. In these systems, atoms couple to the confined optical field of a one-dimensional waveguide. This coupling enables the control of atomic spontaneous emission, thereby allowing the manipulation of light-matter interactions at the single-photon level. The one-dimensional nature of the waveguide not only significantly enhances photon transmission efficiency but also amplifies various quantum interference effects, such as Fano resonance, electromagnetically induced transparency, and absorption[4-7]. With the rapid advancement of nanofabrication technologies, waveguide QED systems have demonstrated significant application potential in key quantum devices, including single-photon switches[1,8,9], quantum routers[5,10,11], single-photon transistors[12,13], isolators[14], and quantum gates[15]. These developments provide strong support for quantum information science and quantum computing.

In recent years, a novel waveguide QED architecture based on "giant atoms" has sparked a research surge. This structure has been successfully realized on various physical experimental platforms, including superconducting qubits coupled to microwave transmission lines[16-19], cold atom-optical lattice coupled systems[20], multi-point coupling of small atoms to meandering waveguides[19,21], giant spin ensembles[22,23], and synthetic dimensions[24,25]. Unlike traditional small atoms, giant atoms have physical dimensions comparable to the optical wavelength. Their non-local multi-point coupling to the waveguide causes photons to accumulate phase while propagating between different coupling points, leading to atomic self-interference effects[26]. These characteristics give rise to a series of novel quantum optical phenomena, such as decoherence-free interactions[27-30], frequency-dependent Lamb shifts[31-33], non-exponential decay[18,34], non-Markovian delay effects[35-39], and unconventional bound states[40-48]. Leveraging these properties, giant atom systems offer new possibilities for achieving efficient single-photon routing and non-reciprocal transmission[49-62].

Notably, chiral coupling systems often exhibit non-reciprocal light transmission characteristics. Cheng et al.[60] discovered that in a system coupling a two-level giant atom to a waveguide, perfect non-reciprocal single-photon transmission can be achieved by synergistically adjusting the accumulated phase and the giant atom dissipation rate. For three-level giant atoms, researchers realized a frequency-tunable single-photon non-reciprocal scattering device by coupling them to a one-dimensional waveguide[63]. Furthermore, related studies indicate that adjusting the giant atom size can flexibly control the number of decoupling points and total reflection points, pointing to new directions for single-photon routing manipulation[64]. However, the aforementioned works are mostly limited to steady-state control systems, making dynamic tunability difficult to achieve. To overcome this limitation, Li et al.[62] innovatively proposed a scheme where a two-level giant atom couples to a waveguide mediated by an optical microcavity. They utilized periodic modulation to reconstruct quantum interference paths and achieved dynamic control of photon scattering by combining this with quantum Floquet theory. Legón et al.[65] theoretically studied directional single-photon routing in a giant-atom-like array coupled to two waveguides. By leveraging the synergistic effects and non-local interference of the array, they successfully constructed an efficient single-photon router with controllable directionality.

Meanwhile, concepts from topological physics have been introduced into the field of quantum optics, opening new avenues for photon control. As early as 2008, Haldane and Raghu[66,67] proposed photonic systems based on the concept of topological insulators. Among these, the Su-Schrieffer-Heeger (SSH) model, as a typical one-dimensional topological lattice, has been widely applied in topological photonics research[68,69]. Its topologically protected edge states can be used to construct waveguides with unidirectional transmission characteristics[70-72].

Research on topological photonics and non-reciprocal transport based on the SSH model continues to deepen. St-Jean et al.[73] constructed an orbital SSH lattice in a semiconductor microcavity polariton system, experimentally realizing laser emission from topological edge states for the first time. Liu et al.[74] systematically investigated the oscillatory behavior of edge states in dissipatively coupled SSH chains, revealing the synergistic effect of non-Hermiticity and topological protection. Liu et al.[75] realized an SSH-type superradiant lattice in thermal atomic vapor from the perspective of the Zak phase. They achieved optical non-reciprocal isolation of up to 20 dB through asymmetric Doppler effects induced by topological phases. These works demonstrate that SSH topological structures can not only realize topological lasers and non-reciprocal isolation but also provide a foundation for exploring the combination of topological edge states and optical field interference effects.

Integrating topological photonics with giant atom quantum optics combines the topological properties of SSH chains with the interference effects of giant atoms. This integration provides key means for the precise manipulation of single-photon states in waveguide QED environments. Wang et al.[76] constructed a non-local coupling system of an SSH chain and a resonator waveguide under tunable boundary conditions. They revealed that single-photon scattering can be directly controlled by the topological phase of the topological giant atom, while bound states are controlled by boundary conditions. Liu et al.[77] studied a system where a topological atom array uniformly couples to a one-dimensional waveguide under open boundary conditions. They found that at specific atomic spacings, the edge state channel is topologically protected and exhibits significant reflection anisotropy. Zhou et al.[78] further investigated a system where a single giant atom non-locally couples to an SSH chain. They discovered that topological effects can strongly regulate the spatial distribution of giant atom-photon bound states and induce topology-dependent dipole-dipole interactions. Additionally, this team successfully constructed an adiabatic topological channel by non-locally coupling a single giant atom to two finite-length SSH chains, achieving precise control over non-local atomic excited state transfer[79]. Recently, You et al.[23] realized unidirectional reflectionless exceptional points in giant spin mirror array experiments. This work demonstrated a new pathway for generating non-reciprocal reflection through multi-point coupling of giant atoms, although it did not involve the regulation of non-reciprocity by topological effects.

Inspired by the aforementioned studies, this paper focuses on investigating single-photon scattering behavior and reflection non-reciprocity in a system where an SSH chain couples to a one-dimensional infinite waveguide. In this system, the finite-length SSH chain consists of two-level atoms, with the first and last atoms simultaneously coupling to the waveguide to form a topological giant atom structure. First, we systematically investigate the influence of the topological properties of the SSH chain, the accumulated phase, and the number of atoms on single-photon scattering behavior. This reveals the intrinsic relationships among the topological phase, accumulated phase, atom number, and reflection characteristics. Second, considering atomic dissipation, we deeply study the non-reciprocal phenomena in scattering. We clarify the synergistic control mechanism of the topological phase, atomic dissipation rate, and accumulated phase on non-reciprocity. We verify that perfect non-reciprocal reflection of resonant incident photons can be achieved by regulating the topological properties of the SSH chain and the atomic dissipation rate under specific accumulated phases. Unlike previous studies on SSH topological atom arrays or giant atom chains coupled to waveguides[77,80], SSH chains coupled to coupled resonator waveguides[76], giant atoms coupled to topological waveguides[78,81,82], and topological edge states and non-reciprocal responses in SSH photonic lattices and superradiant lattices[73-75], this paper considers a finite SSH atom chain as a whole forming a topological giant atom. It couples non-locally to the one-dimensional continuous waveguide only through the first and last atoms. In the related works mentioned above, the topological structure is manifested in the topological waveguide, photonic lattice, topological atom array, or momentum-space superradiant lattice. In contrast, in our model, the topological structure resides within the giant atom, while the waveguide itself serves as a continuous propagation channel. Therefore, this system includes both the topological eigenstates of the SSH chain and the accumulated phase $\theta = kL$ between the two coupling points. In this paper, this accumulated phase serves as an important control degree of freedom introduced by the non-local coupling of the giant atom. It can synergistically regulate the single-photon scattering spectrum and reflection non-reciprocity with the topological parameters of the SSH chain. This work combines the non-local interference characteristics of giant atoms with the unique control capabilities of topological structures, providing theoretical guidance for the design of tunable single-photon transport and non-reciprocal quantum devices in topological giant atom systems.

## 2 System Model and Hamiltonian

This paper considers a system coupling an SSH atomic chain composed of $N$ sites to a one-dimensional infinite waveguide, as shown in Figure 1. The first and last atoms of the SSH atomic chain achieve non-local coupling through two separate positions at $x = 0$ and $x = L$ on the waveguide, forming a topological giant atom structure. Under the rotating wave approximation[83], the total Hamiltonian of the system can be expressed as

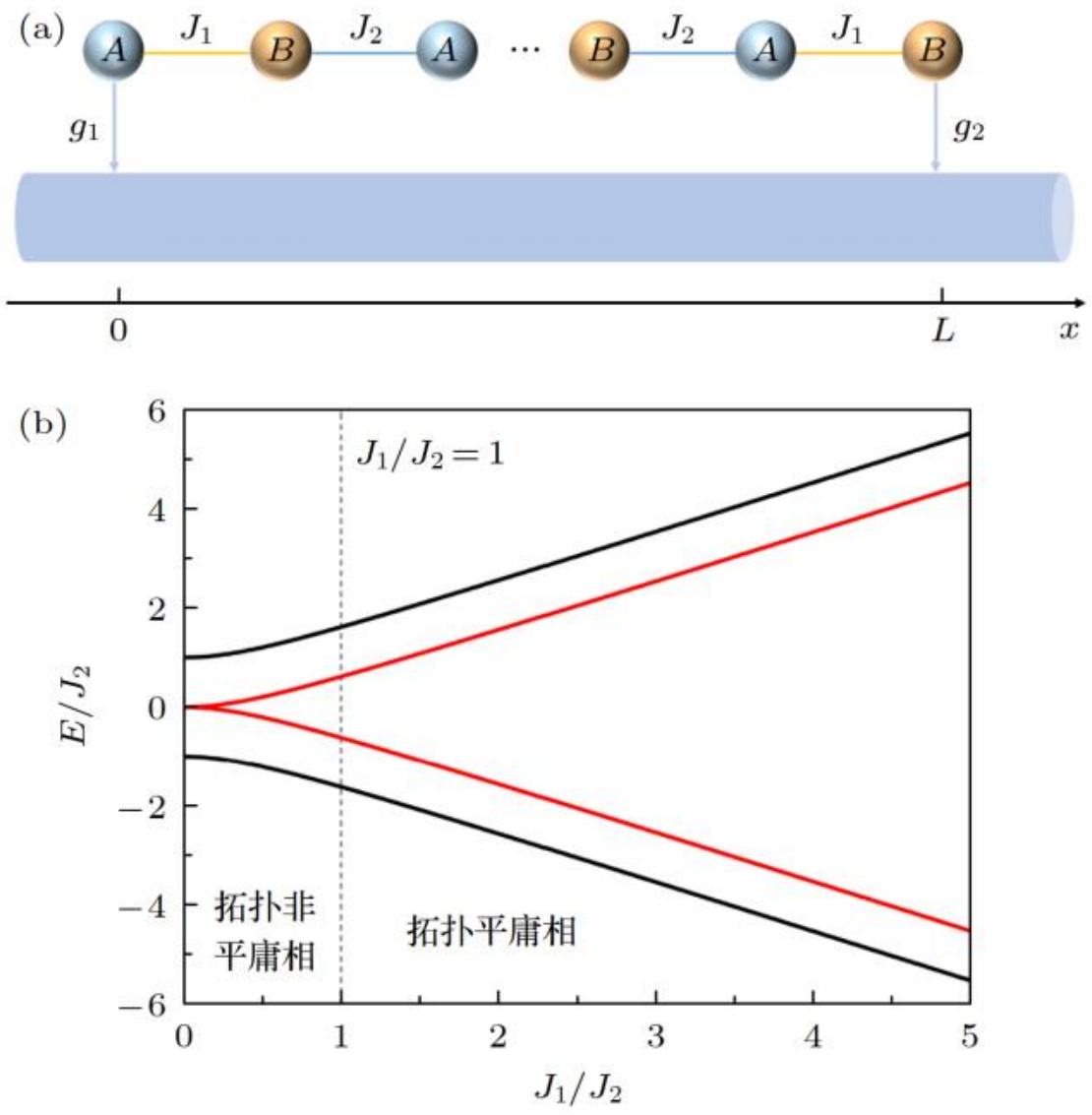

**Fig. 1 (a) Schematic diagram of the coupling of a topological giant atom to a one-dimensional infinite waveguide. The topological giant atom consists of a finite SSH chain formed by two-level atoms, with intra- and intercell coupling strengths $J_1$ and $J_2$, respectively. The SSH chain is coupled to the waveguide through the first and last atoms at $x = 0$ and $x = L$, with coupling strengths $g_1$ and $g_2$. (b) Energy spectrum of the finite SSH chain with $N = 4$ atoms as a function of $J_1/J_2$. The dashed line denotes the topological transition point $J_1/J_2 = 1$. The red curves represent the near-zero-energy branches, which correspond to edge states in the topologically nontrivial phase with $J_1/J_2 < 1$; the black curves represent the bulk states.**

$$H = H_{\mathrm{w}} + H_{\mathrm{SSH}} + H_{\mathrm{I}}, \tag{1}$$

Here, $H_{\mathrm{w}}$ denotes the free Hamiltonian of the waveguide; $H_{\mathrm{SSH}}$ represents the Hamiltonian of the topological giant atom; and $H_{\mathrm{I}}$ is the interaction Hamiltonian between the topological giant atom and the waveguide. In real space, their specific forms are expressed as follows ($\hbar = 1$)[84]:

$$H_{\mathrm{w}} = \mathrm{i}v_{\mathrm{g}} \int \mathrm{d}x \left[ -c_{\mathrm{R}}^{\dagger}(x) \frac{\partial}{\partial x} c_{\mathrm{R}}(x) + c_{\mathrm{L}}^{\dagger}(x) \frac{\partial}{\partial x} c_{\mathrm{L}}(x) \right], \tag{2}$$

$$\begin{aligned} H_{\mathrm{SSH}} = {} & J_1 \sum_{l=1}^{N/2} \left( \sigma_{A,l}^{\dagger} \sigma_{B,l} + \mathrm{H.c.} \right) \\ & + J_2 \sum_{l=1}^{(N-2)/2} \left( \sigma_{A,l+1}^{\dagger} \sigma_{B,l} + \mathrm{H.c.} \right) \\ & + \sum_{l=1}^{N/2} (\omega_{\mathrm{a}} - \mathrm{i}\gamma) \left( \sigma_{A,l}^{\dagger} \sigma_{A,l} + \sigma_{B,l}^{\dagger} \sigma_{B,l} \right), \end{aligned} \tag{3}$$

$$\begin{aligned} H_{\mathrm{I}} = {} & g_1 \int \mathrm{d}x \delta(x) \left[ c_{\mathrm{R}}^{\dagger}(x) \sigma_{A,1} + c_{\mathrm{L}}^{\dagger}(x) \sigma_{A,1} + \mathrm{H.c.} \right] \\ & + g_2 \int \mathrm{d}x \delta(x - L) \left[ c_{\mathrm{R}}^{\dagger}(x) \sigma_{B,N/2} \right. \\ & \left. + c_{\mathrm{L}}^{\dagger}(x) \sigma_{B,N/2} + \mathrm{H.c.} \right], \end{aligned} \tag{4}$$

Here, $N$ denotes the number of atoms constituting the SSH chain, with the even-$N$ case considered here; $c_{\mathrm{R}}^{\dagger}(x)$ $(c_{\mathrm{R}}(x))$ and $c_{\mathrm{L}}^{\dagger}(x)$ $(c_{\mathrm{L}}(x))$ represent the creation (annihilation) operators for photons propagating to the right and left, respectively, at position $x$ in the waveguide; $v_{\mathrm{g}}$ is the group velocity of the photons; $J_1$ and $J_2$ denote the intracell and intercell coupling strengths in the SSH chain, respectively; $\sigma_{s,l}^{\dagger}$ $(\sigma_{s,l})$ $(s = A, B)$ represents atomic raising (lowering) operators at sublattice $s$ of the $l$-th unit cell; $\omega_{\mathrm{a}}$ is the transition frequency of atoms $A$ and $B$, assumed to be identical for both atoms; $\gamma$ denotes the atomic dissipation rate; $\delta(x)$ and $\delta(x - L)$ are Dirac $\delta$ functions, indicating that the giant atom couples to the waveguide only at $x = 0$ and $x = L$, with coupling strengths $g_1$ and $g_2$, respectively; $\mathrm{H.c.}$ denotes the Hermitian conjugate term.

It should be noted that the number of atoms in a finite SSH chain can be either even or odd, corresponding to different boundary structures of the finite chain. When $N$ is even, the SSH chain consists of $N/2$ complete unit cells, with equal numbers of atoms on sublattices $A$ and $B$. This configuration is commonly adopted in finite SSH models[85].

In this case, edge states in the topologically nontrivial phase typically appear in pairs at both ends of the chain, with the terminal atoms belonging to different sublattices. This study focuses on this specific configuration. If $N$ is odd, the number of atoms on the two sublattices becomes unequal. This sublattice imbalance introduces a zero-energy mode associated with chiral symmetry[86]. Furthermore, the terminal atoms belong to the same sublattice, resulting in endpoint coupling mechanisms that differ from those in the even-$N$ case. Therefore, the scattering problem for the odd-$N$ case requires separate modeling and cannot be directly derived from the results presented here.

At the initial time, a photon with energy $kv_{\mathrm{g}}$ enters the waveguide from the left end. In the single-excitation subspace, the eigenstates of the system can be expressed as[51,76,87]

$$
\begin{aligned}
|E\rangle = {} & \int \mathrm{d}x \left[ \psi_{\mathrm{R}}(x) c_{\mathrm{R}}^{\dagger}(x) + \psi_{\mathrm{L}}(x) c_{\mathrm{L}}^{\dagger}(x) \right] |\emptyset\rangle \\
& + \sum_{l=1}^{N/2} u_l \sigma_{A,l}^{\dagger} |\emptyset\rangle + \sum_{l=1}^{N/2} v_l \sigma_{B,l}^{\dagger} |\emptyset\rangle,
\end{aligned}
\tag{5}
$$

In the equation, $\psi_{\mathrm{R}}(x)$ ($\psi_{\mathrm{L}}(x)$) denotes the single-photon wave function propagating to the right (left) in the waveguide; $|\emptyset\rangle$ represents the vacuum state, where no photons exist in the waveguide and all atoms in the SSH chain remain in the ground state; $u_l$ ($v_l$) indicates the excitation amplitude of atom $A$ ($B$) in the $l$-th unit cell. The eigenvalue equation $H|E\rangle = E|E\rangle$ yields:

$$
-\mathrm{i}v_{\mathrm{g}} \frac{\partial}{\partial x} \psi_{\mathrm{R}}(x) + g_1 u_1 \delta(x) + g_2 v_{N/2} \delta(x - L) = E\psi_{\mathrm{R}}(x),
\tag{6a}
$$

$$
\mathrm{i}v_{\mathrm{g}} \frac{\partial}{\partial x} \psi_{\mathrm{L}}(x) + g_1 u_1 \delta(x) + g_2 v_{N/2} \delta(x - L) = E\psi_{\mathrm{L}}(x),
\tag{6b}
$$

$$
\begin{aligned}
& (\omega_{\mathrm{a}} - E - \mathrm{i}\gamma) u_l + J_1 v_l + J_2 v_{l-1} \\
& \quad + g_1 \delta_{l,1} [\psi_{\mathrm{R}}(0) + \psi_{\mathrm{L}}(0)] = 0,
\end{aligned}
\tag{6c}
$$

$$
\begin{aligned}
& (\omega_{\mathrm{a}} - E - \mathrm{i}\gamma) v_l + J_1 u_l + J_2 u_{l+1} \\
& \quad + g_2 \delta_{l,N/2} [\psi_{\mathrm{R}}(L) + \psi_{\mathrm{L}}(L)] = 0,
\end{aligned}
\tag{6d}
$$

Here, $l = 1, 2, \cdots, N/2$, with $v_0 = 0$ and $u_{N/2+1} = 0$; $\delta_{l,m}$ denotes the Kronecker delta. The photon wave functions $\psi_{\mathrm{R}}(x)$ and $\psi_{\mathrm{L}}(x)$ can be expressed as

$$
\psi_{\mathrm{R}}(x) = \mathrm{e}^{\mathrm{i}kx} [\theta(-x) + a\theta(x)\theta(L - x) + t\theta(x - L)],
\tag{7}
$$

$$
\psi_{\mathrm{L}}(x) = \mathrm{e}^{-\mathrm{i}kx} [r\theta(-x) + b\theta(x)\theta(L - x)],
\tag{8}
$$

Here, $r$ and $t$ denote the reflection and transmission amplitudes of photons, respectively; $a$ and $b$ represent the probability amplitudes of the rightward and leftward optical fields, respectively, within the region $0 < x < L$ between the two coupling points; $\theta(x)$ is the step function, where $\theta(0) = 1/2$. For $N = 4$, we solve Eqs. (6)—(8) simultaneously. By integrating Eqs. (6a) and (6b) near the two coupling points, we derive the corresponding jump conditions. The resulting expressions for the scattering amplitudes are as follows:

$$r = \frac{\mathrm{i}\Delta' Q_1 \left(\Gamma_1 + \Gamma_2 \mathrm{e}^{2\mathrm{i}\theta}\right) - Q_2 \mathrm{e}^{\mathrm{i}\theta} - Q_3 \left(\mathrm{e}^{2\mathrm{i}\theta} - 1\right)}{-\mathrm{i}\Delta' Q_1 \left(\Gamma_1 + \Gamma_2\right) + Q_2 \mathrm{e}^{\mathrm{i}\theta} + Q_3 \left(\mathrm{e}^{2\mathrm{i}\theta} - 1\right) + \left(\Delta'^2 - J_1^2\right)^2 - \Delta'^2 J_2^2}, \tag{9}$$

$$t = \frac{\left(\Delta'^2 - J_1^2\right)^2 - \Delta'^2 J_2^2 + \mathrm{i} Q_2 \sin\theta}{-\mathrm{i}\Delta' Q_1 \left(\Gamma_1 + \Gamma_2\right) + Q_2 \mathrm{e}^{\mathrm{i}\theta} + Q_3 \left(\mathrm{e}^{2\mathrm{i}\theta} - 1\right) + \left(\Delta'^2 - J_1^2\right)^2 - \Delta'^2 J_2^2}, \tag{10}$$

Here, the introduced parameters are $Q_1 = \Delta'^2 - J_1^2 - J_2^2$, $Q_2 = 2\mathrm{i}J_1^2 J_2 \sqrt{\Gamma_1 \Gamma_2}$, and $Q_3 = (\Delta'^2 - J_2^2)\Gamma_1 \Gamma_2$; $\Delta' = \Delta - \mathrm{i}\gamma$ denotes the complex detuning considering atomic dissipation, where $\Delta = \omega_{\mathrm{a}} - E$ represents the detuning between the atom and the incident photon; $\theta = kL$ indicates the cumulative phase accumulated by the photon propagating through the two coupling points in the waveguide; and $\Gamma_s = g_s^2/v_{\mathrm{g}}$ ($s = 1, 2$) represents the decay rate of photon emission from the atom into the waveguide at $x = 0$ or $x = L$.

To investigate the nonreciprocal phenomenon of photon scattering, we consider the case where photons are incident from the right end of the waveguide. The wave functions of the photons in the waveguide, $\tilde{\psi}_{\mathrm{R}}(x)$ and $\tilde{\psi}_{\mathrm{L}}(x)$, can be expressed as

$$\tilde{\psi}_{\mathrm{R}}(x) = \mathrm{e}^{\mathrm{i}kx}[\tilde{a}\theta(x)\theta(L - x) + \tilde{r}\theta(x - L)], \tag{11}$$

$$\tilde{\psi}_{\mathrm{L}}(x) = \mathrm{e}^{-\mathrm{i}kx}[\tilde{t}\theta(-x) + \tilde{b}\theta(x)\theta(L - x) + \theta(x - L)]. \tag{12}$$

Here, $\tilde{r}$ and $\tilde{t}$ denote the reflection and transmission amplitudes of the photon, respectively; $\tilde{a}$ and $\tilde{b}$ represent the probability amplitudes of the right- and left-propagating optical fields, respectively, within the region $0 < x < L$ between the two coupling points of the waveguide. Similarly, the expressions for the reflection and transmission amplitudes are derived as

$$\tilde{r} = \frac{\mathrm{i}\Delta' Q_1 \left(\Gamma_1 + \Gamma_2 \mathrm{e}^{-2\mathrm{i}\theta}\right) - Q_2 \mathrm{e}^{-\mathrm{i}\theta} + Q_3 \left(\mathrm{e}^{-2\mathrm{i}\theta} - 1\right)}{-\mathrm{i}\Delta' Q_1 \left(\Gamma_1 + \Gamma_2\right) + Q_2 \mathrm{e}^{\mathrm{i}\theta} + Q_3 \left(\mathrm{e}^{2\mathrm{i}\theta} - 1\right) + \left(\Delta'^2 - J_1^2\right)^2 - \Delta'^2 J_2^2}, \tag{13}$$

$$\tilde{t} = \frac{\left(\Delta'^2 - J_1^2\right)^2 - \Delta'^2 J_2^2 + \mathrm{i} Q_2 \sin\theta}{-\mathrm{i}\Delta' Q_1 \left(\Gamma_1 + \Gamma_2\right) + Q_2 \mathrm{e}^{\mathrm{i}\theta} + Q_3 \left(\mathrm{e}^{2\mathrm{i}\theta} - 1\right) + \left(\Delta'^2 - J_1^2\right)^2 - \Delta'^2 J_2^2}. \tag{14}$$

The expressions for the scattering amplitudes in Eqs. (9), (10), (13), and (14) indicate that the transmission and reflection amplitudes depend on several parameters when incident from different ports. These parameters include the photon-atom detuning, the coupling strength between the topological giant atom and the waveguide, the accumulated phase, and the intracell and intercell coupling strengths of the SSH chain. Based on these expressions, the single-photon transmittance and reflectance can be calculated using the following definitions: $T = |t|^2$, $R = |r|^2$, $\tilde{T} = |\tilde{t}|^2$, and $\tilde{R} = |\tilde{r}|^2$. Subsequently, we discuss the influence of these parameters on single-photon scattering behavior through numerical simulations based on the theoretical results above.

## 3 Regulation of Single-Photon Scattering Properties

We first consider the ideal case where the system is lossless ($\gamma = 0$). In this scenario, probability conservation holds for photons, implying $R + T = 1$. Consequently, we focus solely on the reflectance $R$. To simplify the calculations, we assume equal coupling strengths between the topological giant atom and the waveguide ($\Gamma_1 = \Gamma_2 = \Gamma$). Under this condition, Eq. (9) simplifies to

$$r = \frac{\mathrm{i}\Gamma\Delta \left(\Delta^2 - J_1^2 - J_2^2\right)\left(1 + \mathrm{e}^{2\mathrm{i}\theta}\right) - 2\mathrm{i} J_1^2 J_2 \Gamma \mathrm{e}^{\mathrm{i}\theta} - \left(\Delta^2 - J_2^2\right)\Gamma^2 \left(\mathrm{e}^{2\mathrm{i}\theta} - 1\right)}{-2\mathrm{i}\Gamma\Delta \left(\Delta^2 - J_1^2 - J_2^2\right) + 2\mathrm{i} J_1^2 J_2 \Gamma \mathrm{e}^{\mathrm{i}\theta} + \left(\Delta^2 - J_2^2\right)\Gamma^2 \left(\mathrm{e}^{2\mathrm{i}\theta} - 1\right) + \left(\Delta^2 - J_1^2\right)^2 - \Delta^2 J_2^2}. \tag{15}$$

Equation (15) indicates that the single-photon reflectivity depends on parameters such as the photon-atom detuning, the coupling strength between the topological giant atom and the waveguide, the accumulated phase, and the intracell and intercell coupling strengths of the SSH chain. The following discussion examines the influence of these parameters on single-photon reflectivity. Since the topological properties of the SSH chain depend on the ratio of intracell to intercell coupling strengths, $J_1/J_2$[85], one can investigate the reflection behavior of single photons when the SSH chain is in different topological phases by tuning $J_1/J_2$. Figure 2(a) illustrates the variation of reflectivity $R$ with respect to $J_1/J_2$ and detuning $\Delta$. The reflection spectrum is symmetric about the resonance point ($\Delta = 0$). However, significant differences exist between the parameter regions where $J_1/J_2 < 1$ and $J_1/J_2 > 1$. This implies that the SSH chain exerts distinctly different regulatory effects on photon scattering in different topological phases.

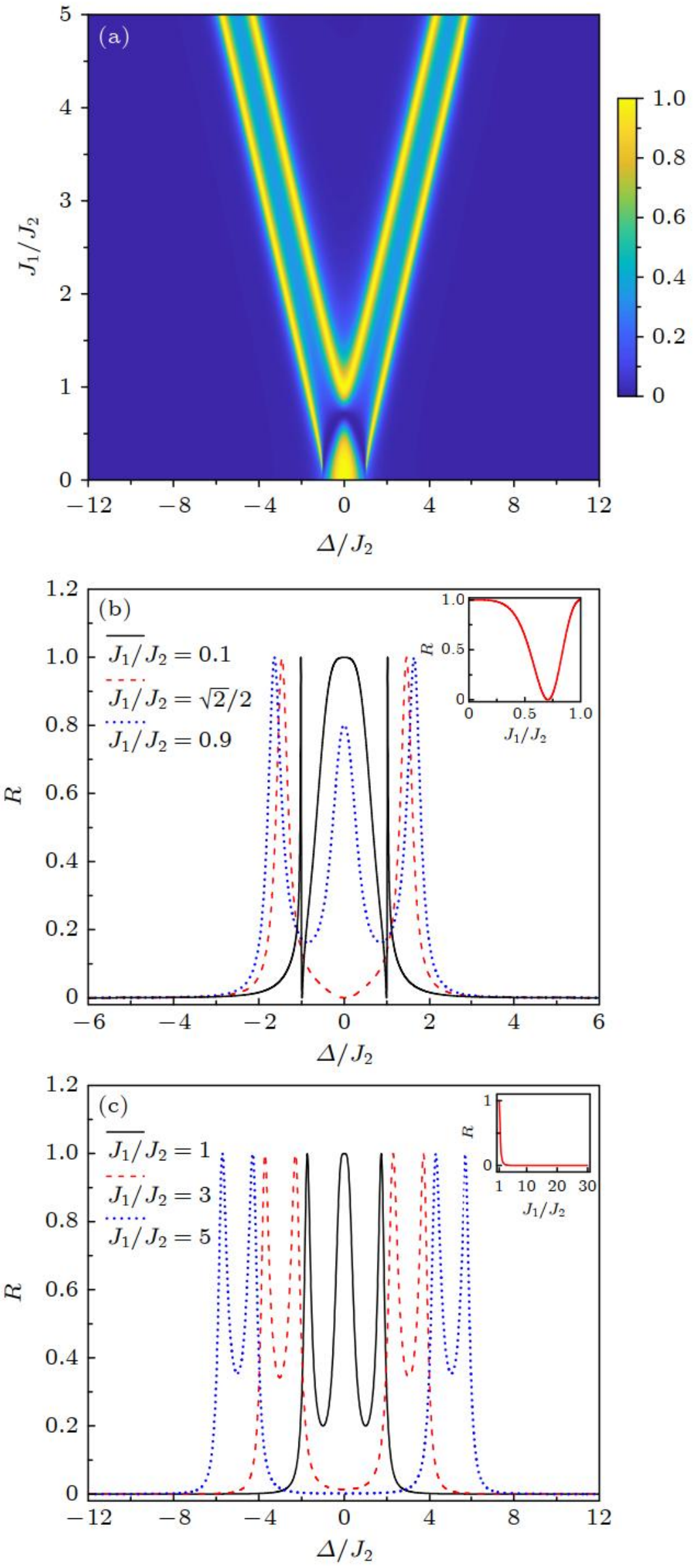

**Fig. 2 (a) The reflection rate $R$ as a function of the detuning $\Delta$ and the ratio of intra- to intercell coupling strengths $J_1/J_2$; (b), (c) the variation curves of $R$ as a function of $\Delta$ for different values of $J_1/J_2$ when $J_1/J_2 < 1$ and $J_1/J_2 \geqslant 1$. The insets show $R$ as a function of $J_1/J_2$ at $\Delta = 0$. The other parameters are set as $\Gamma/J_2 = 0.5$, $\theta = \pi/2$.**

To clearly reveal the influence of topological structure, the energy spectrum of the SSH chain shown in Fig. 1(b) is plotted. In the topologically nontrivial phase region where $J_1/J_2 < 1$, there exist two edge state branches near zero energy and two bulk state branches. The topological giant atom couples to the waveguide through its terminal atoms. Its edge states have large wavefunction components at the two endpoints, thereby significantly participating in photon scattering near resonance. This results in a broad reflection structure near $\Delta = 0$. In contrast, the sharp reflection peaks in the non-resonant region mainly originate from bulk state modes far from zero energy. It should be noted that the scattering spectrum is not a simple copy of the energy spectrum of an isolated SSH chain. For a short chain with $N = 4$, finite-size hybridization occurs between the left and right edge states, so their energies are not strictly zero[85]. Furthermore, when the finite SSH chain is coupled to the waveguide, the continuous waveguide degrees of freedom can be eliminated. The scattering response of the system can be understood using an effective non-Hermitian Hamiltonian[3]: $H_{\mathrm{eff}} = H_{\mathrm{SSH}}^{(0)} + \Sigma_{\mathrm{WG}} - \mathrm{i}\gamma \sum_{s,l} \sigma_{s,l}^{\dagger} \sigma_{s,l}$. Here, the summation index $l$ runs over all unit cells, and $s = A, B$ labels the two sublattices within each unit cell. $H_{\mathrm{SSH}}^{(0)}$ denotes the Hamiltonian of the isolated SSH chain without atomic dissipation terms, and $\Sigma_{\mathrm{WG}}$ represents the self-energy term induced by the waveguide. For the model in this paper, the self-energy term mainly arises from radiative losses due to the coupling of the terminal atoms to the waveguide, as well as nonlocal coupling modulated by the accumulated phase between the two coupling points. Therefore, the positions of the scattering peaks are related to the effective eigenenergies of the finite SSH chain. The peak intensity and linewidth also depend on the wavefunction components of the corresponding eigenmodes at the terminal coupling points, the waveguide-induced linewidth, and the coherent interference generated by the two-point coupling of the giant atom[3,76,77]. This also indicates that the broad reflection structure near resonance observed in Fig. 2 results from the combined effect of near-zero-energy edge state modes and the waveguide-induced linewidth, rather than two completely separated narrow peaks. When the parameters satisfy the destructive interference condition, a reflection dip may appear at the resonance point even in the topologically nontrivial phase.

On this basis, Figs. 2(b) and 2(c) show the single-photon reflection spectra of the system in two different topological phases, respectively. Fig. 2(b) presents the reflection spectra for three cases: $J_1/J_2 = 0.1$, $\sqrt{2}/2$, and $0.9$. As seen from the figure, when $J_1/J_2 = 0.1$, the reflection spectrum exhibits a three-peak structure. The peak at the resonance point is broad, while the non-resonant peaks on both sides are relatively sharp. When $J_1/J_2 = \sqrt{2}/2$, the reflection peak at the resonance point evolves into a reflection dip ($R = 0$), indicating complete photon transmission. This is a manifestation of the aforementioned destructive interference effect. Further increasing $J_1/J_2$ to 0.9 causes a reflection peak to reappear at the resonance point, but with $R < 1$. In this case, the system is in the topologically nontrivial phase. The broad reflection structure at the resonance point corresponds directly to edge-state-related modes, whereas the sharp reflection peaks at non-resonant points are associated with bulk states. The inset in Fig. 2(b) shows the complete evolution of the reflectivity $R$ at the resonance point as a function of $J_1/J_2$. It can be observed that within the range $J_1/J_2 \in [0,1]$, $R$ exhibits non-monotonic behavior, decreasing first and then increasing as $J_1/J_2$ increases. Notably, the minimum value $R = 0$ occurs at $J_1/J_2 = \sqrt{2}/2$, which corresponds to the red dashed line in the figure. To explain the single-photon reflection behavior at the resonance point, we substitute $\Delta = 0$ into Eq. (15) to obtain:

$$R = \frac{4J_2^2\Gamma^2\left(J_1^2 - J_2\Gamma\sin\theta\right)^2}{\left(J_1^4 + J_2^2\Gamma^2\right)\left(J_1^2 - 2J_2\Gamma\sin\theta\right)^2 + J_1^2J_2^2\Gamma^2\left(3J_1^2 - 4J_2\Gamma\sin\theta\right)}. \tag{16}$$

Consequently, when $J_1/J_2 = \sqrt{\Gamma\sin\theta/J_2}$, $R = 0$, indicating that resonant incident photons undergo no reflection. When $J_1/J_2 = 0$ or $J_1/J_2 = \sqrt{2\Gamma\sin\theta/J_2}$, $R = 1$, meaning resonant photons achieve complete reflection. Unlike the reflection behavior at the resonance point, the intensity of reflection peaks at non-resonant points remains constant. However, their spacing gradually increases with $J_1/J_2$, reflecting the shift of bulk energy levels as the dimerization parameter changes.

In the topologically trivial phase where $J_1/J_2 > 1$, the finite SSH chain lacks channels related to topological edge states. Scattering is primarily determined by bulk-related modes. Therefore, as shown in Fig. 2(c), the strong reflection structure near the resonance point gradually disappears. Reflection peaks mainly appear in non-resonant regions far from $\Delta = 0$, and their positions shift toward larger detuning as $J_1/J_2$ increases. Specifically, when $J_1/J_2 = 1$, the reflection spectrum exhibits three high-reflection peaks. At the resonance point, $R = 1$, indicating that incident photons are completely reflected in this case. When $J_1/J_2 = 3$, the high-reflection peak at the resonance point vanishes, and four symmetric reflection peaks emerge in the non-resonant region. As $J_1/J_2$ further increases to 5, a weak reflection platform with $R \approx 0$ gradually forms near $\Delta = 0$. The inset illustrates that the reflectivity $R$ of resonant incident photons decays rapidly as $J_1/J_2$ increases. Furthermore, analysis of Eq. (16) indicates that $R$ approaches 0 when $J_1/J_2 \gg 1$. Physically, $J_1 > J_2$ corresponds to the topologically trivial phase of the SSH chain. In the strong dimerization limit where $J_1/J_2 \gg 1$, the system lacks near-zero-energy edge state channels. Consequently, resonant photons struggle to produce strong reflection through edge state channels. Similar phenomena of weak reflection at resonance have also been observed in other finite SSH topological giant atom scattering systems[76].

These phenomena indicate significant differences in the reflection behavior of resonant incident photons when the SSH atomic chain is in different topological phases. Specifically, in the topologically non-trivial phase ($J_1 < J_2$), the presence of edge states often leads to broad reflection peaks at the resonance point. Conversely, when the system is in the trivial phase ($J_1 > J_2$), the absence of edge states causes the strong reflection peak at the resonance point to disappear, significantly reducing reflectivity. This phenomenon suggests that photon scattering can be controlled by tuning the SSH chain into different topological phases. This provides new avenues for topological devices and non-reciprocal quantum devices[76].

Next, we investigate the regulatory effect of accumulated phase on single-photon reflection behavior. Figs. 3(a) and 3(f) illustrate the reflection characteristics of the system in different topological phases, using $J_1/J_2 = 0.1$ and $3$ as examples, respectively. In both cases, $R$ varies periodically with $\theta$ with a period of $2\pi$. However, its relationship with $\Delta$ differs significantly. When the system is in the topologically non-trivial phase (Fig. 3(a)), photon reflection behavior is concentrated near $\Delta = 0$. Away from the resonance region, photons primarily transmit. In contrast, in the topologically trivial phase (Fig. 3(f)), photons at the resonance point almost completely transmit. Nearly symmetric complete reflection peaks appear on both sides away from the resonance point, forming a sharp contrast with the behavior in the topologically non-trivial phase.

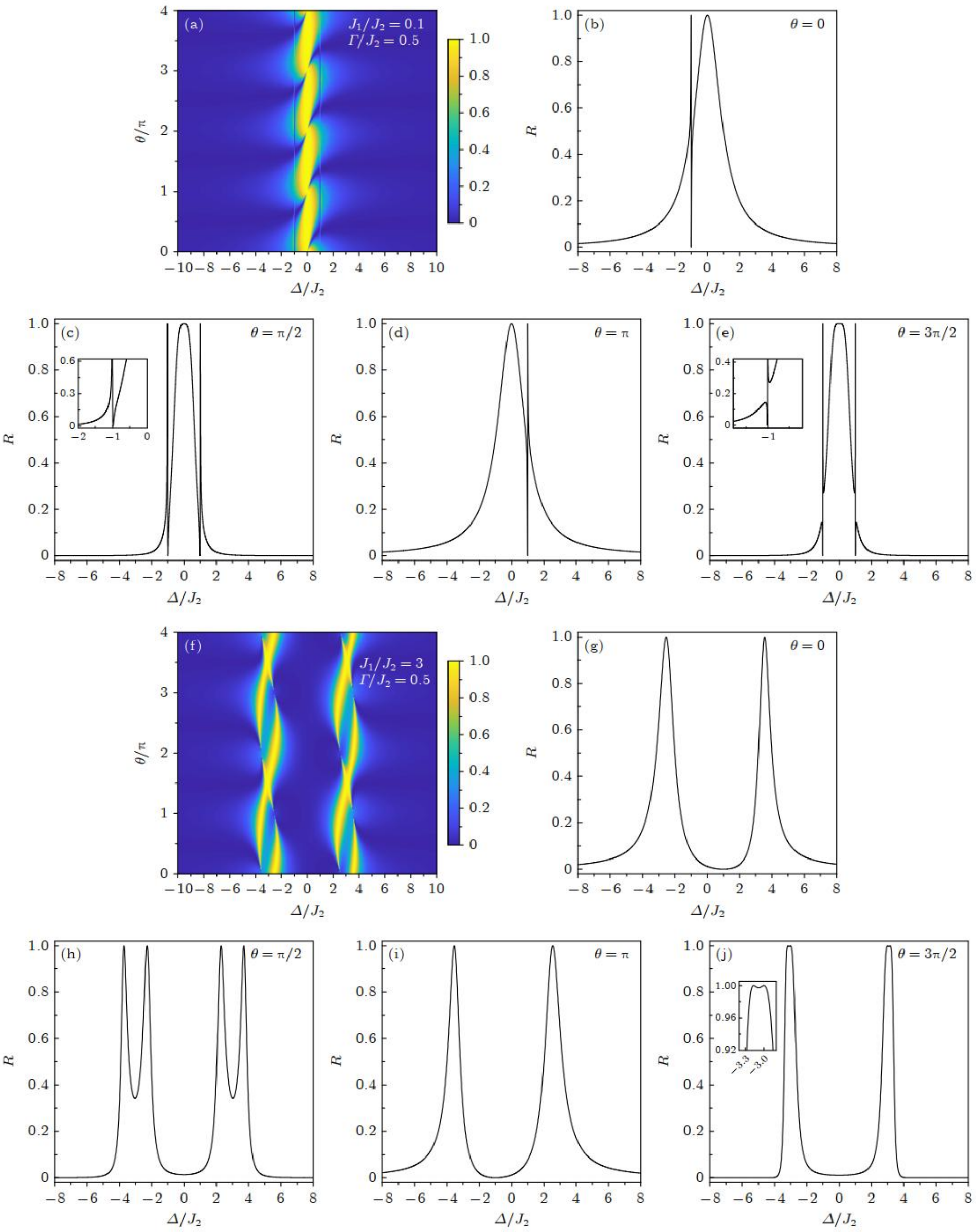

**Fig. 3 (a), (f) The variation of the reflection rate $R$ as a function of the detuning $\Delta$ and the accumulated phase $\theta$ when $J_1/J_2 = 0.1$ and $J_1/J_2 = 3$; (b)–(e) and (g)–(j) show the curves corresponding to (a) and (f) at several typical accumulated phases ($\theta = 0, \pi/2, \pi, 3\pi/2$). The other parameters are set as $\Gamma/J_2 = 0.5$.**

To elucidate the influence of the accumulated phase, Figure 3(b)-(e) selects four typical values of $\theta \in [0,2\pi]$ and plots the reflection curves for the system in the topologically nontrivial phase. When $\theta = 0$ (Figure 3(b)), the phase difference between the two coupling points is zero, causing interference effects to vanish. In this case, the scattering behavior of the giant atom resembles that of a regular atom. The reflection spectrum exhibits a double-peak structure, with peaks located near the resonance point and in the negative detuning region. When $\theta = \pi$ (Figure 3(d)), the reflection spectrum is mirror-symmetric to the $\theta = 0$ case with respect to the resonance point. The double peaks are situated near the resonance point and in the positive detuning region. When $\theta = \pi/2$ (Figure 3(c)) and $3\pi/2$ (Figure 3(e)), the reflection spectra both exhibit a triple-peak structure. Here, $R \neq 1$ at the resonance point, whereas $R = 1$ at the side peaks. The curve profiles under these two phases are highly similar. However, a comparison of the insets reveals significant differences in detail. Similarly, Figures 3(g)-(j) discuss the impact of the accumulated phase on photon reflection behavior when the system is in the trivial phase. When $\theta = 0$ (Figure 3(g)), the reflection spectrum shows two peaks that are approximately symmetric about $\Delta = 0$. The reflectivity at the resonance point is $R \approx 0$. This behavior is similar to that in the topologically nontrivial phase. This curve is also mirror-symmetric to the $\theta = \pi$ case (Figure 3(i)) with respect to the resonance point. When $\theta = \pi/2$ (Figure 3(h)), the reflection spectrum exhibits perfect reflection peaks that are pairwise symmetric about $\Delta = 0$. When $\theta = 3\pi/2$ (Figure 3(j)), the main plot displays only two reflection peaks. However, the inset reveals that each main peak actually hides a pair of split sub-peaks. This four-peak structure corresponds to the bulk scattering characteristics of the topologically trivial phase.

To understand these phenomena, we analyze Equation (15). It is evident that when $\theta = 2n\pi$ ($n$ is a non-negative integer), the reflection peaks are located at $\Delta = [-J_2 \pm \sqrt{J_2^2 + 4J_1^2}]/2$. This corresponds to Figures 3(b) and 3(g). When $\theta = (2n + 1)\pi$ ($n$ is a non-negative integer), the reflection spectrum also exhibits a double-peak structure. The reflection peaks are located at $\Delta = [J_2 \pm \sqrt{J_2^2 + 4J_1^2}]/2$, corresponding to Figures 3(d) and 3(i). When $\theta = (4n + 1)\pi/2$ ($n$ is a non-negative integer), the condition for perfect photon reflection is

$$\Delta^2 = [2J_1^2 + J_2^2 \pm \sqrt{4J_1^2J_2^2 + J_2^4 + 8J_1^2J_2\Gamma}]/2.$$

Depending on the parameter values, the number of perfect reflection peaks may be two or four, corresponding to Fig. 3(c) and Fig. 3(h). Similarly, when $\theta = (4n + 3)\pi/2$ ($n$ is a non-negative integer), the condition for perfect photon reflection is

$$\Delta^2 = [2J_1^2 + J_2^2 \pm \sqrt{4J_1^2J_2^2 + J_2^4 - 8J_1^2J_2\Gamma}]/2.$$

At this point, the number of perfect reflection peaks also depends on the selection of system parameters, which corresponds to Figs. 3(e) and 3(j). These results indicate that by tuning the accumulated phase, one can not only periodically modulate the reflection behavior of photons but also adjust the frequencies of perfectly reflected photons.

Next, we discuss the influence of the number of atoms in the SSH chain on photon reflection behavior, examining scenarios where the system resides in different topological phases. Figs. 4(a)-(c) illustrate the variation of reflectivity $R$ with detuning $\Delta$ for different numbers of atoms in the topologically nontrivial phase ($J_1/J_2 = 0.1$). In this topological phase, the reflection spectra are symmetric about $\Delta = 0$ for atom counts of $N = 4$, 6, and 10. Broad peaks appear at resonance points, whereas peaks at non-resonant points are sharper. Notably, the number of non-resonant peaks is $N - 2$. This phenomenon can be explained as follows: In the topologically nontrivial phase, the SSH chain supports two topologically protected degenerate zero-energy edge states and $N - 2$ non-zero bulk states[85]. The zero-energy modes are localized at the boundary sites of the system with exponential decay, resulting in maximum reflectivity near the resonance point. In contrast, the reflection peaks at non-resonant points are associated with bulk states. Since the energies of bulk states are symmetrically distributed around the zero-energy state, $N - 2$ reflection peaks form in the non-resonant region, symmetric about $\Delta = 0$. Figs. 4(d)-(f) present the case where the system is in the topologically trivial phase ($J_1/J_2 = 3$). It can be observed that the reflection spectra remain symmetric about $\Delta = 0$. A weak reflection platform with $R \approx 0$ forms at the resonance point, and the number of reflection peaks directly corresponds to the number of atoms $N$ participating in light-matter interaction. This occurs because, in the topologically trivial phase, the SSH chain features two energy bands separated by a finite bandgap. There are no isolated edge states, only $N$ bulk states[88]. Consequently, no reflection peak appears at the resonance point, while $N$ reflection peaks emerge in the symmetric regions on either side. This indicates that the number of reflection peaks is jointly determined by the topological phase and the number of atoms, allowing for precise control over the peak count by tuning the number of atoms.

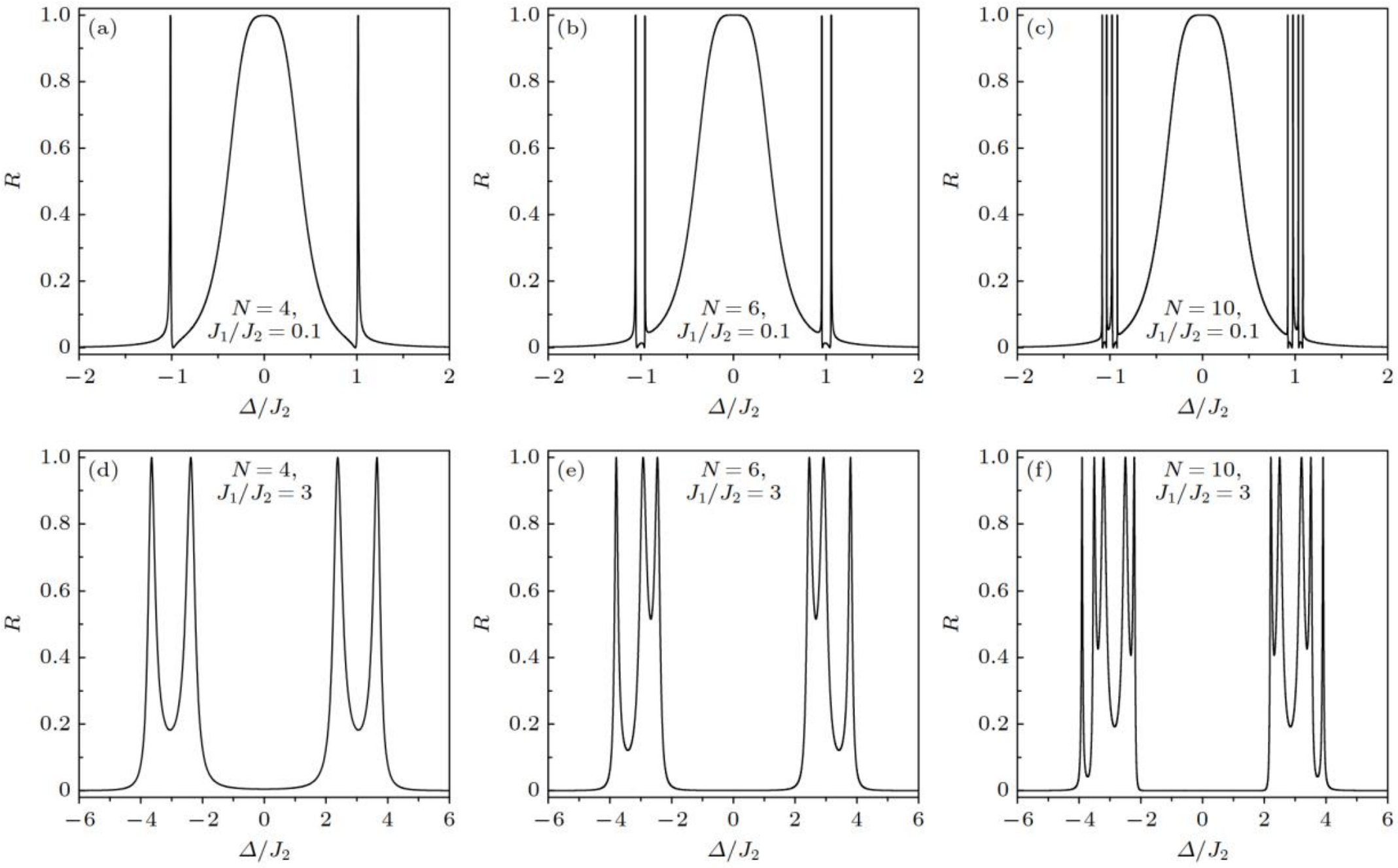

**Fig. 4 The effect of the number of atoms in SSH chain on the photon reflection behavior: (a)–(c) and (d)–(f) display the change of the reflection rate $R$ as a function of the detuning $\Delta$ for different atomic number when $J_1/J_2 = 0.1$ and $J_1/J_2 = 3$. The other parameters are set as $\Gamma/J_2 = 0.3$, $\theta = \pi/2$.**

It should be noted that the number of atoms $N$ considered here is small. As $N$ increases, the topological energy spectrum structure of the SSH chain becomes clearer in the scattering spectrum. The bulk state energy levels become denser, leading to more compact reflection peaks in the non-resonant regions. In the topologically non-trivial phase, finite-size hybridization between the left and right edge states weakens as the chain length increases. The near-zero energy modes approach zero energy more closely, stabilizing the scattering structure induced by edge state channels near the resonance points. As $J_1/J_2$ approaches the topological phase transition point, bulk state energy levels gradually enter the low-detuning region, resulting in a richer multi-peak structure in the reflection spectrum. Upon entering the trivial phase, the near-zero energy edge state channels disappear, and scattering becomes dominated by bulk state channels. Therefore, increasing the number of atoms clarifies the contributions of edge and bulk states to the scattering spectrum. However, due to the finite size of the system, scattering changes near the phase transition point remain smooth transitions rather than abrupt jumps.

The aforementioned reflection peaks are closely related to the radiative properties of the effective eigenmodes. After eliminating the waveguide degrees of freedom, the system can be described by an effective non-Hermitian Hamiltonian. Its complex eigenvalues $\varepsilon_{\mathrm{n}} = \Omega_{\mathrm{n}} - \mathrm{i}\kappa_{\mathrm{n}}$ determine the resonance position $\Omega_{\mathrm{n}}$ and the radiative linewidth $\kappa_{\mathrm{n}}$. Modes with smaller effective linewidths correspond to weakly radiative or subradiant channels, appearing as narrow peaks in the reflection spectrum. This aligns with the physical picture in waveguide QED, where subradiant states determine narrow-peak scattering[89]. However, in the topological giant atom model presented here, only the terminal atoms couple to the waveguide. The reflection peaks are also modulated by the endpoint wavefunction projection and accumulated phase. Consequently, the number of peaks does not directly equal the number of subradiant states but is jointly determined by the SSH chain topology, endpoint coupling, and waveguide-induced linewidth.

Disorder is inevitable in practical systems. Here, we consider three typical types of disorder: coupling strength disorder within the SSH chain, atomic frequency disorder, and accumulated phase disorder between the two coupling points. Following related studies on disorder[77,90], we introduce random perturbations around the ordered parameters. The specific treatments are as follows: For coupling strength disorder, the nearest-neighbor coupling in the finite SSH chain is modified as $J_\mu \rightarrow J_\mu(1 + \eta_\mu)$, where $\eta_\mu$ takes random values within $[-0.1,0.1]$. For atomic frequency disorder, the frequency of the $j$-th atom is adjusted to $\omega_{\mathrm{a}} \rightarrow \omega_{\mathrm{a}} + \epsilon_j$, with $\epsilon_j \in [-0.05J_2, 0.05J_2]$. For accumulated phase disorder, we set $\theta = \pi/2$ and modify it to $\theta \rightarrow \theta + \delta\theta$, where $\delta\theta \in [-0.1\pi, 0.1\pi]$. Here, $J_\mu$ represents the various nearest-neighbor bonds in the chain. We select $J_1/J_2 = 0.1$, which lies deep within the topologically non-trivial region. The weak to moderate disorder described above does not drive the system across the topological phase transition point. Therefore, this discussion primarily focuses on the stability of topological reflection features against parameter perturbations. We analyze the impact of these three types of disorder on single-photon reflection behavior individually below.

Figure 5 shows the variation of reflectivity $R$ with detuning $\Delta/J_2$ for both the ordered case and cases with added disorder. The figure indicates that none of the three types of disorder destroy the broad reflection structure near $\Delta = 0$ generated by the near-zero energy boundary state channels. This suggests that the reflection features in this resonant region exhibit good robustness against moderate disorder. In contrast, the narrow reflection peaks and valleys in the non-resonant regions are more sensitive to disorder, showing peak shifts, broadening, and local oscillations. This sensitivity arises because the narrow peaks originate from bulk state channels and their interference with the waveguide coupling, making them more responsive to changes in energy level positions and phase conditions. Comparing the effects of the three types of disorder, coupling strength disorder and atomic frequency disorder primarily shift the positions of bulk state peaks by altering the effective eigenenergy levels of the SSH chain, with minimal disturbance to the central broad reflection structure. Accumulated phase disorder, however, directly affects the coherent interference conditions between the two coupling points, causing more pronounced fluctuations near the edges of reflection peaks and narrow peaks. These results indicate that the main scattering features in the topological giant atom do not require ideal conditions with strictly zero disorder and can be preserved within a certain range. However, the narrow resonance structures related to bulk states are relatively sensitive to disorder.

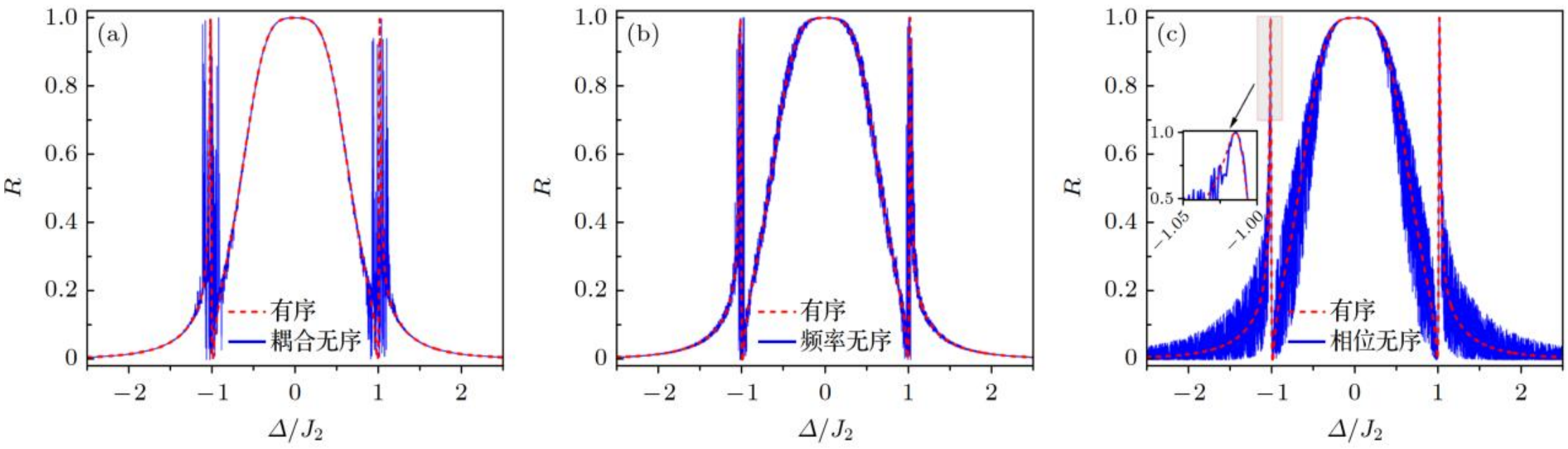

**Fig. 5 Effects of three types of disorder on the reflection spectra of the topological giant atom: (a) Effect of the hopping-strength disorder in the SSH chain on the reflection rate *R*; (b) effect of the atomic-frequency disorder on the reflection rate *R*; (c) effect of the accumulated-phase disorder on the reflection rate *R*. The red dashed curves denote the ordered case, while the blue solid curves denote the reflection spectra in the presence of the corresponding disorder. The other parameters are set as $J_1/J_2 = 0.1$, $\Gamma/J_2 = 0.5$, $\theta = \pi/2$.**

## 4 Nonreciprocity of Single-Photon Reflection Modulated by Topological Giant Atoms

This section investigates the nonreciprocity of single-photon scattering. We consider the case where atoms in the SSH chain exhibit dissipation ($\gamma \neq 0$) and the coupling strengths between the two end atoms of the SSH chain and the waveguide are unequal($\Gamma_1 \neq \Gamma_2$). Based on Eqs. (9), (10), (13), and (14), we readily obtain $T = \tilde{T}$ and $R \neq \tilde{R}$. This indicates that photon transmission is reciprocal, whereas reflection exhibits nonreciprocity. To quantify this effect, we introduce the nonreciprocity degree $I = (R - \tilde{R})/(R + \tilde{R})$, where $R$ and $\tilde{R}$ denote the reflectivities for single photons incident from the left and right ends of the waveguide, respectively.

We next focus on the nonreciprocity degree of photon reflection at the resonance point. From Eqs. (9) and (13), we obtain:

$$I = \frac{4\gamma\left(\Gamma_2 - \Gamma_1\right)\left(J_1^2 + J_2^2 + \gamma^2\right)\left[J_1^2 J_2\sqrt{\Gamma_1\Gamma_2} - \Gamma_1\Gamma_2\left(J_2^2 + \gamma^2\right)\sin\theta\right]\sin\theta}{4\left[\Gamma_1\Gamma_2\left(J_2^2 + \gamma^2\right)\sin\theta - J_1^2 J_2\sqrt{\Gamma_1\Gamma_2}\right]^2 + \gamma^2\left(\Gamma_1^2 + \Gamma_2^2 + 2\Gamma_1\Gamma_2\cos 2\theta\right)\left(J_1^2 + J_2^2 + \gamma^2\right)^2}. \tag{17}$$

Equation (17) indicates that the nonreciprocity of resonant photons depends on parameters such as the topological giant atom-waveguide coupling strength, the accumulated phase, the intracell and intercell coupling strengths of the SSH chain, and atomic dissipation. By definition, when $I = 0$ (i.e., $R = \tilde{R}$), the reflection behavior of resonant photons incident from the left and right ends is identical, implying reciprocal reflection in the waveguide. When $I \neq 0$ (i.e., $R \neq \tilde{R}$), the reflection is nonreciprocal for photons input from opposite directions. Specifically, the nonreciprocity reaches its extreme values when $I = 1$ (i.e., $\tilde{R} = 0$, $R \neq 0$) or $I = -1$ (i.e., $R = 0$, $\tilde{R} \neq 0$), a condition referred to as perfect nonreciprocity. Analysis of Equation (17) yields the conditions for photon nonreciprocity: $\gamma \neq 0$, $\Gamma_1 \neq \Gamma_2$, $\sin\theta \neq 0$, and $J_1^2 J_2 \neq \sqrt{\Gamma_1 \Gamma_2}(J_2^2 + \gamma^2)\sin\theta$. Furthermore, perfect nonreciprocity is achievable when $\sin\theta = \pm 1$, which corresponds to $\theta = (2n + 1)\pi/2$ where $n$ is a non-negative integer.

Based on this analysis, we investigate the influence of system parameters on photon reflection nonreciprocity when $\theta = \pi/2$. Figure 6(a) illustrates the variation of $I$ with atomic dissipation $\gamma$ and the ratio of intracell to intercell hopping strengths $J_1/J_2$ at the resonance point. Three lines divide the plot into four distinct nonreciprocity regions. The black dotted line corresponds to $I = 0$, serving as the boundary between $I > 0$ and $I < 0$. The black dashed line and the white dot-dashed line on either side represent $I = 1$ and $I = -1$, respectively. Notably, the two types of perfect nonreciprocity correspond to different topological phases: $I = 1$ occurs in the region where $J_1/J_2 > 1$ (topologically trivial phase), while $I = -1$ occurs where $J_1/J_2 < 1$ (topologically nontrivial phase). Figures 6(b) and 6(c) display the reflection curves for these two maximal nonreciprocity cases. Figure 6(b) shows the reflection curves when the system is in the topologically trivial phase. Near the resonance point, $R \neq \tilde{R}$, indicating reflection nonreciprocity. At the resonance point, $\tilde{R} = 0$ and $R \neq 0$, demonstrating perfect nonreciprocity at $\Delta = 0$. However, the two curves nearly coincide far from the resonance point, implying that photon reflection is reciprocal under large detuning. Figure 6(c) presents the reflection curves for the topologically nontrivial phase. Similar to Figure 6(b), the system exhibits nonreciprocal characteristics near the resonance point and achieves perfect nonreciprocity at resonance, while nonreciprocity vanishes under large detuning. Unlike Figure 6(b), here $R = 0$ and $\tilde{R} \neq 0$ for resonant photons. Note that swapping $\Gamma_1$ and $\Gamma_2$ in Equation (17) exchanges the reflection behavior of resonant photons incident from the left and right ends of the waveguide. The inset illustrates this scenario, clearly showing the interchange of the two reflection curves.

This indicates that swapping $\Gamma_1$ and $\Gamma_2$ is equivalent to performing a mirror operation on the system, thereby exchanging the photon reflection behavior.

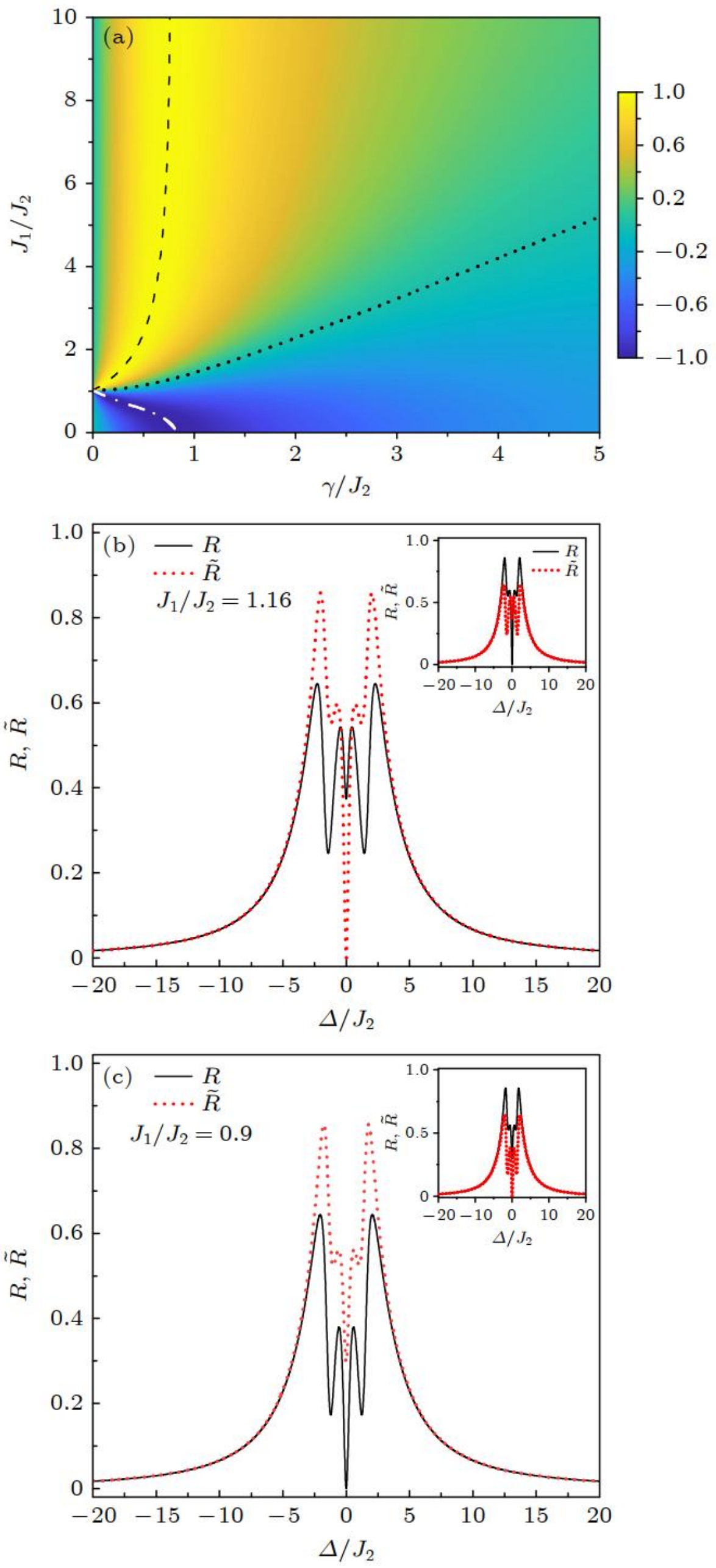

**Fig. 6 (a) The degree of nonreciprocity *I* as a function of the atomic dissipation rate $\gamma/J_2$ and the ratio of intra- to intercell coupling strength $J_1/J_2$; (b), (c) the reflection rate *R* and $\tilde{R}$ as a function of the detuning $\Delta$ for photon incident from the left and the right ports of the waveguide, when $J_1/J_2 = 1.16$ and $J_1/J_2 = 0.9$ respectively. The insets show the cases after exchanging the coupling strengths of** the two end atoms of the SSH chain **to the waveguide ($\Gamma_1 \leftrightarrow \Gamma_2$). The other parameters are set as $\Gamma_1/J_2 = 0.36$, $\Gamma_2/J_2 = 3$, $\theta = \pi/2$, $\gamma/J_2 = 0.1$.**

Next, Fig. 7(a) illustrates the influence of the cumulative phase $\theta$ and dissipation $\gamma$ on the nonreciprocity of photon reflection at the resonance point. It is evident that the nonreciprocity varies periodically with $\theta$ with a period of $2\pi$. Four regions with the darkest colors appear in the figure, indicating maximum nonreciprocity. According to Eq. (17), the $\theta$ values in these regions are determined to be $p\pi/2$ ($p = 1,3,5,7$). Furthermore, although nonreciprocity originates from time-reversal symmetry breaking caused by atomic dissipation into the external environment, the degree of nonreciprocity does not vary monotonically with $\gamma$. This nonmonotonic behavior stems from the competition between dissipation and coherent interference. When $\gamma = 0$, the system lacks irreversible loss channels. In this case, asymmetric left-right coupling and cumulative phase alone are generally insufficient to produce significant nonreciprocal reflection responses[49]. Moderate dissipation can cooperate with asymmetric coupling and cumulative phase to enhance direction-dependent scattering[91,92]. However, when $\gamma$ is excessively large, photons are more likely to be lost to the external environment through atomic dissipation channels rather than being reradiated into the waveguide via coherent paths between the two coupling points[49]. This process weakens the reflection differences induced by giant atom interference and coupling asymmetry. Consequently, maximum nonreciprocity occurs in regions with small but nonzero dissipation. Fig. 7(b) compares the reflection coefficient curves as a function of $\gamma$ for the cases of $\theta = \pi/2$ and $\theta = 3\pi/2$. When $\gamma = 0$, both cases satisfy $R = \tilde{R}$, indicating that photon reflection is reciprocal in the absence of dissipation. When $\gamma \neq 0$, the reflection curves for photons incident from the left and right ports no longer coincide, implying that the system exhibits nonreciprocal characteristics. Maximum nonreciprocity appears at low dissipation levels. Moreover, compared with the $\theta = \pi/2$ case, the $\gamma$ corresponding to maximum nonreciprocity is slightly larger for $\theta = 3\pi/2$, which is consistent with the results in Fig. 7(a). In addition, the figure reveals that the dependence of reflectivity on $\theta$ is more pronounced at small $\gamma$. As $\gamma$ increases, atomic dissipation gradually dominates the optical response of the system, and the reflectivities for different $\theta$ values converge. This observation further corroborates the conclusion from Fig. 7(a) that nonreciprocity decreases with increasing dissipation.

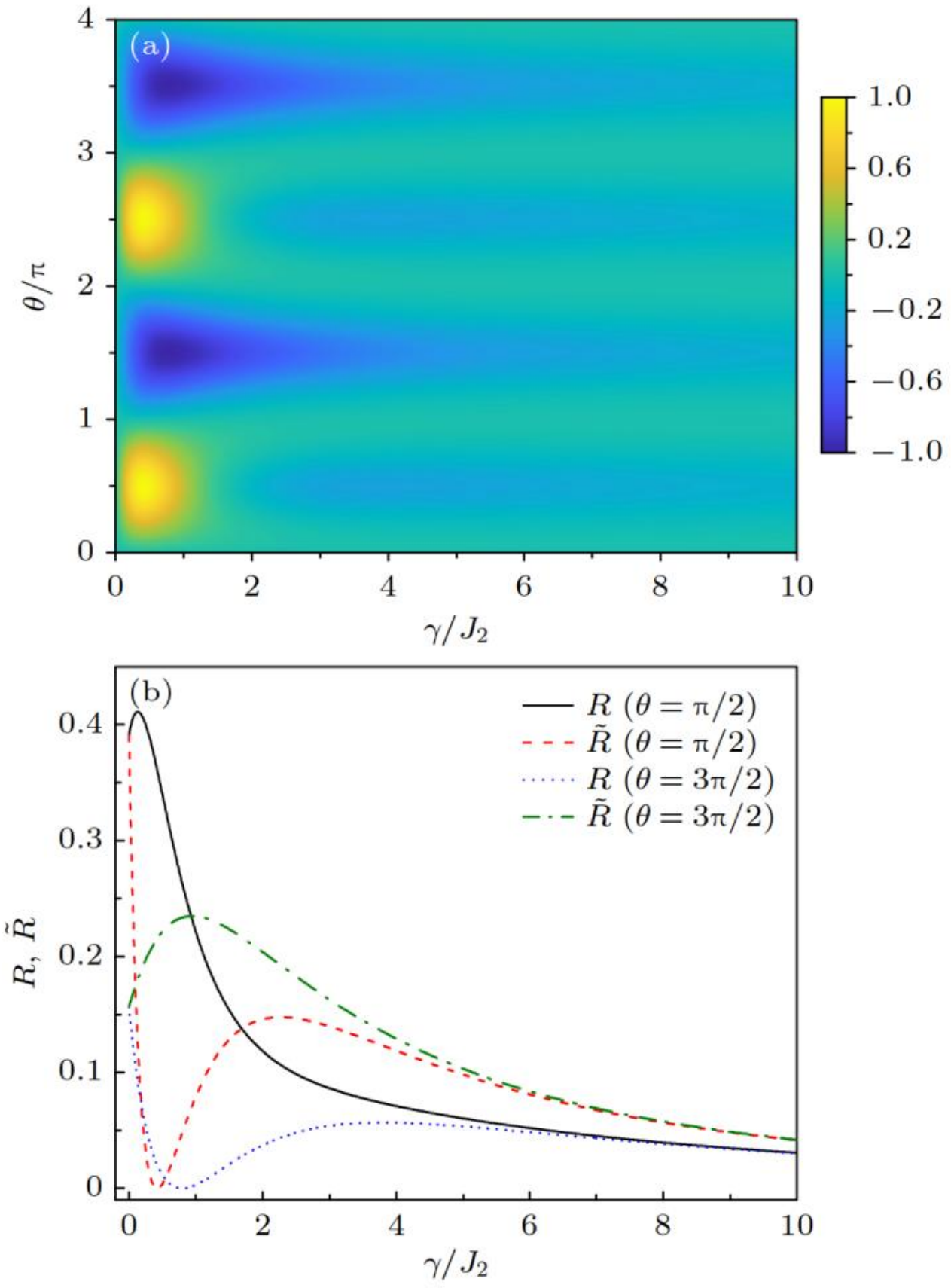

**Fig. 7 (a) Dependence of the degree of nonreciprocity $I$ on the atomic dissipation rate $\gamma/J_2$ and the accumulated phase $\theta/\pi$; (b) the reflection rate $R$ and $\tilde{R}$ as a function of the atomic dissipation rate $\gamma/J_2$ for photon incident from the left and the right ports of the waveguide at the different accumulated phases $\theta$. The other parameters are set as $\Gamma_1/J_2 = 0.36$, $\Gamma_2/J_2 = 3$, $J_1/J_2 = 2$, $\Delta = 0$.**

Finally, it should be noted that the above conclusions regarding the number of reflection peaks and their topological correlation apply to cases with an even $N$. If $N$ is odd, sublattice imbalance introduces zero-energy modes protected by chiral symmetry[86]. In this scenario, the first and last atoms reside on the same sublattice, resulting in endpoint coupling distinct from the even-$N$ case. Consequently, the nontrivial phase supports only a single edge state, and the number of bulk states becomes $N - 1$. The reflection structure near resonance points and the number of non-resonant peaks change accordingly, necessitating renewed modeling and analysis. Nevertheless, the physical mechanisms underlying the reflection nonreciprocity revealed in this section-atomic dissipation, asymmetric left-right coupling, and non-zero accumulated phase-remain valid for odd $N$.

## 5 Conclusion

This paper systematically investigates the single-photon scattering properties of a giant atom coupled to a one-dimensional infinite waveguide, where the giant atom is formed by an SSH chain. Using the real-space method, we derived analytical expressions for scattering amplitudes and elucidated the physical mechanisms of single-photon scattering. Theoretical analysis indicates that the single-photon scattering behavior in this system is jointly determined by parameters such as the topological properties of the SSH chain, photon-atom detuning, the coupling strength between the topological giant atom and the waveguide, the accumulated phase, and atomic dissipation. In the ideal dissipation-free scenario, tuning the ratio of intracell to intercell hopping strengths in the SSH chain allows the system to enter different topological phases. Under these conditions, the behavior of resonant photons can be continuously tuned between complete reflection and complete transmission. This phenomenon is closely related to the presence or absence of edge states in the topological chain, whereas reflection peaks at non-resonant frequencies are associated with the bulk state structure. This characteristic provides a new direction for designing broadband stealth or reflective photonic devices. Meanwhile, the accumulated phase not only periodically modulates photon scattering behavior but also shifts the frequency required for complete reflection, fully demonstrating the capability of interference effects to regulate photon transport. Furthermore, the number of reflection peaks is jointly determined by the topological phase and the number of atoms: in the topologically nontrivial phase, the number of non-resonant peaks follows the $N-2$ rule; in the trivial phase, it follows the $N$ rule. The essence of this difference lies in the varying number of bulk states in the two topological phases.

Additionally, we discussed the impact of disorder in coupling strength, atomic frequency, and accumulated phase on the reflection spectrum of the topological giant atom. The study finds that within the range of weak to moderate disorder, the broad reflection structure induced by near-zero-energy edge state channels near the resonance region is well preserved. This reflects the insensitivity of this topological scattering feature to parameter perturbations. In contrast, the narrow reflection peaks in the non-resonant region, generated by bulk state channels and their interference effects, are more sensitive to disorder, exhibiting peak shifts, broadening, or local oscillations. Thus, the primary resonant scattering in this system can be maintained without strictly ordered ideal conditions, while the fine scattering structures related to bulk states are more sensitive to disorder.

When considering the general case with system dissipation, the system exhibits reflection nonreciprocity while transmission remains reciprocal. Theoretical analysis shows that perfect nonreciprocal reflection can be achieved under specific accumulated phases by synergizing the topological properties of the SSH chain with the atomic dissipation rate. Notably, nonreciprocity appears only near resonance points and vanishes in the large detuning regime. Furthermore, swapping the coupling strengths of the first and last atoms to the waveguide is equivalent to performing a mirror operation on the system, thereby exchanging the reflection behaviors. The degree of nonreciprocity varies periodically with the accumulated phase, and perfect nonreciprocal reflection is achievable only at specific accumulated phases.

The main physical feature of this work lies in treating a finite SSH atomic chain as a whole to form a topological giant atom, which couples nonlocally to a one-dimensional continuous waveguide only through its first and last atoms. In this structure, the topological eigenstates of the SSH chain determine the boundary and bulk state channels in different topological phases, while the accumulated phase between the two spatially separated coupling points introduces nonlocal interference modulation characteristic of giant atoms. Therefore, single-photon scattering is no longer determined solely by the energy spectrum of the SSH chain but is jointly regulated by topological eigenstates, accumulated phase, atom number, and dissipation. Our results indicate that this synergistic mechanism can effectively modulate the reflection spectrum and reflection nonreciprocity, achieving perfect nonreciprocal reflection of resonant photons under specific parameters.

Regarding experimental implementation, superconducting quantum circuits offer a feasible pathway. In this platform, the frequencies of artificial atoms, inter-atomic coupling, coupling to transmission lines, and non-waveguide dissipation can be flexibly designed. Previous experiments have realized multi-point coupling between artificial giant atoms and waveguides in superconducting circuits, observing interference effects[19] and local phase modulation[93] characteristic of giant atoms. These provide technical references for the accumulated phase and direction-dependent scattering discussed in this paper. For specific implementation, the intracell and intercell couplings $J_1$ and $J_2$ of the SSH chain can be controlled via tunable couplers or parametric modulation. Coupling the first and last atoms to two separate positions on the same meandering transmission line realizes the nonlocal coupling of the topological giant atom. The accumulated phase $\theta$ can be altered by adjusting the spacing between coupling points or the incident frequency, while the atomic dissipation rate $\gamma$ can be tuned via Purcell channels or dissipation engineering. The main experimental challenges lie in simultaneously maintaining precise tunability of coupling, stability of the phase between the two coupling points, and appropriate dissipation levels, while avoiding strong decoherence that could destroy topological edge states and interference effects. Therefore, the proposed scheme is experimentally feasible within the current framework of superconducting waveguide QED technology.

Based on the above results, this paper provides a theoretical scheme for realizing tunable single-photon transport using topological giant atoms. By combining the topological structure of the SSH chain with the nonlocal interference effects of giant atoms, one can flexibly adjust the reflection spectrum, reflection directionality, and degree of nonreciprocity at the single-photon level. This mechanism offers potential pathways for designing highly directional single-photon routers, reflective nonreciprocal devices, and tunable quantum switches.

## Data Availability Statement

The associated data for this paper are accessible in the Science Data Bank at https://doi.org/10.57760/sciencedb.j00213.00266.